\documentclass{article}

\usepackage{arxiv}

\usepackage[utf8]{inputenc} %
\usepackage[T1]{fontenc}    %
\usepackage[numbers]{natbib} %
\usepackage{hyperref}       %
\usepackage{url}            %
\usepackage{booktabs}       %
\usepackage{amsfonts}       %
\usepackage{nicefrac}       %
\usepackage{microtype}      %
\usepackage{lipsum}
\usepackage{graphicx}
\usepackage{tabularx}
\usepackage{subcaption}
\usepackage{xcolor}
\usepackage{listings}
\usepackage{float}
\newfloat{listing}{tbp}{lol}
\floatname{listing}{Listing}
\graphicspath{ {./images/} }

\title{CROPRA: Crop Model Reuse and Orchestration}

\author{
  Hao Zhao,
  Zichen Liu\thanks{Corresponding author.},
  Congcong Zheng, Honglong Zhao, Yucheng Zhang\\
  Institute of Computing Technology\\
  Chinese Academy of Sciences\\
  6 Kexueyuan Nanlu, Zhongguancun, Haidian, Beijing, China \\
  \texttt{\{zhaohao,liuzichen,zhengcongcong,zhaohonglong,zhangyucheng\}@ict.ac.cn} \\
}

\begin{document}
\maketitle
\begin{abstract}
	Architectural mismatches, heterogeneous programming languages, and
	incompatible state interfaces hinder model reuse and composition across crop
	modeling systems. We present CROPRA, a Python-based framework for
	non-intrusive runtime model reuse and orchestration within a single host
	process. Cross-language bridges, role-based interface contracts, pipeline
	composition, and explicit state exchange enable existing scientific
	implementations to be reused, replaced, and jointly orchestrated without
	redefining the crop-level execution sequence. By separating component
	selection from workflow execution, CROPRA provides a common environment for
	constructing hybrid models and systematically comparing alternative process
	combinations. Experiments using DSSAT maize across six water and nitrogen
	treatments reproduced baseline grain yield and maximum leaf area index with
	default implementations and demonstrated reuse across crops and between
	DSSAT and APSIM. Among these compositions, a senescence substitution reduced
	the relative root mean square error of maximum leaf area index from 14\% to
	5\%, highlighting the potential of component reuse and orchestration to
	improve selected simulation outputs. To further support model refinement
	through artificial intelligence (AI), CROPRA connected coupled process-based
	simulations to a Gaussian
	process surrogate and Bayesian optimization workflow. Its shared execution,
	state-exchange, and parameter-update facilities enabled automated evaluation
	of candidate parameters across hybrid configurations, linking learning-based
	search directly to reusable model components. Cultivar calibration served as
	a case study, reducing mean held-out composite relative error by 19.2\%
	across the tested configurations. Although reuse incurs additional
	computational costs and does not guarantee improved predictive accuracy,
	CROPRA establishes a practical foundation for cross-system model composition
	and AI-assisted experimentation, supporting iterative refinement of existing
	crop models through reusable components and flexible orchestration.
\end{abstract}


\section{Introduction}

Crop growth modeling and simulation have long been an important area of
agronomic research. Over the past several decades, substantial effort has gone
into developing crop models that support research on climate change, food
security, and related topics. In parallel, advances in software engineering
have driven a shift from standalone crop models to integrated frameworks,
referred to here as cropping modeling systems. Established systems such as
DSSAT \shortcites{jonesDSSATCroppingSystem2003}
\citep{jonesDSSATCroppingSystem2003}, APSIM/APSIMX
\shortcites{holzworthAPSIMEvolutionNew2014}
\citep{holzworthAPSIMEvolutionNew2014}, and WOFOST
\shortcites{dewit25YearsWOFOST2019} \citep{dewit25YearsWOFOST2019} provide
robust environments and extensible frameworks for reusing existing models
within each system to build new simulations and for developing new models.

However, these systems have evolved independently, and their constituent models
differ substantially in the physiological mechanisms they represent and the
programming languages in which they are implemented. Although models can often
be reused within a given system, reusing them across systems remains a major
challenge. This issue was first highlighted in a special issue of the European
Journal of Agronomy associated with the 2nd International Symposium on
``Modelling Cropping Systems'' two decades ago
\shortcites{donatelliModellingCroppingSystems2002}
\citep{donatelliModellingCroppingSystems2002} and remained a major challenge a
decade later \shortcites{holzworthAgriculturalProductionSystems2015}
\citep{holzworthAgriculturalProductionSystems2015}. Over the past decade,
considerable effort has been devoted to addressing this issue through
initiatives such as the Agricultural Model Intercomparison and Improvement
Project \shortcites{rosenzweigAgriculturalModelIntercomparison2013}
\citep{rosenzweigAgriculturalModelIntercomparison2013}. Crop2ML
\shortcites{midingoyiCrop2MLOpensourceMultilanguage2021,
	midingoyiCropModelingFrameworks2023}
\citep{midingoyiCrop2MLOpensourceMultilanguage2021} and its follow-up work
\citep{midingoyiCropModelingFrameworks2023} provide a framework for
compile-time model reuse, in which Crop2ML serves as a domain-specific language
(DSL) and an intermediate representation for translating models across
programming languages and cropping modeling systems. However, domain-specific
languages are generally not Turing complete, and Crop2ML is no exception, as it
cannot express complex logic and computations
\citep{liangChapter5Programming2020}. To overcome this limitation, Crop2ML
incorporates external code files, such as Cython (\texttt{.pyx}) files, an
approach that is essentially a form of code rewriting. Moreover, the
development and maintenance of DSL toolchains typically require substantial
engineering effort and a sustained investment of resources
\citep{stojanovicDesignImplementationDomainspecific2026}. \texttt{yggdrasil}
\citep{langYggdrasilPythonPackage2019} enables runtime model reuse and
orchestration by exchanging input and output data through files between systems
running as independent processes. However, because \texttt{yggdrasil} does not
directly manage source code or static and dynamic libraries, it may use
resources inefficiently. Furthermore, it does not support runtime adjustment of
simulation settings or model parameters, a capability that is critical for
integrating crop models with deep learning workflows. Tools and technologies
developed in related fields may also support model reuse. For example, the
Basic Model Interface \citep{huttonBasicModelInterface2020} defines a
standardized interface for numerical models. Similarly, web-oriented frameworks
\citep{gao_coupling_2019} used in environmental modeling may offer transferable
design principles for cropping modeling systems. Despite these efforts,
cross-system model reuse remains a significant barrier to interoperability
among cropping modeling systems.

Meanwhile, machine learning (ML) has been increasingly used to advance crop
modeling research \shortcites{sweet_transdisciplinary_2025}
\citep{sweet_transdisciplinary_2025}. Although ML has been widely applied to
end-to-end yield prediction \shortcites{barbosaModelingYieldResponse2020}
\citep{chuEndtoendModelRice2020, barbosaModelingYieldResponse2020}, typically
relying on large-scale data collection \citep{markEthicsUsingAI2019} or on
computer vision and remote sensing \citep{liViSTUbiquitousModel2023}, its
integration with crop modeling, particularly process-based modeling systems
such as DSSAT and APSIM/APSIMX, has also attracted considerable attention
\shortcites{aderele_integrating_2025} \citep{aderele_integrating_2025}. This
integration can be achieved at two levels. At the top level, ML operates as a
standalone process that interacts with cropping modeling systems to correct
simulation results \shortcites{xie_coupling_2025, han_knowledge-guided_2025}
\citep{xie_coupling_2025, han_knowledge-guided_2025}. At the deeper level, ML
models can be embedded within crop growth models to emulate specific
physiological processes, such as photosynthesis
\shortcites{varghese_machine_2023, khruschev_machine_2022, urbas_machine_2021,
	ebrahimi_derakhshan_data-driven_2025} \citep{varghese_machine_2023,
	khruschev_machine_2022} and root stress responses \citep{urbas_machine_2021,
	ebrahimi_derakhshan_data-driven_2025}. These ML models can replace the
corresponding process models within cropping modeling systems to form a fully
functional crop simulation.

However, mainstream cropping modeling systems, as currently designed and
implemented, are not yet ready for ML integration. First, at the top level,
training ML models typically requires dynamic parameter adjustment and thus
tight coupling between the ML workflow and the simulation system. At present,
most systems can operate only as independent processes, making training
inefficient. Second, at the deeper level, replacing process models with ML
models requires a highly flexible framework that can interface with mainstream
ML frameworks, which are typically implemented in Python. Although some systems
use well-designed component frameworks, such as PMF
\shortcites{brownPlantModellingFramework2014}
\citep{brownPlantModellingFramework2014} in APSIM/APSIMX, most mainstream
cropping modeling systems have historically been developed in Fortran, C\#, and
other programming languages, making them difficult to integrate with mainstream
ML frameworks. Considerable effort has been devoted to addressing this problem.
The DSSAT community provides a Python framework, \texttt{pythia}
\citep{pythia_dssatpythia_2026}, which essentially serves as a Python wrapper
for executing the DSSAT main program, which is still not ready for ML
integration. The WOFOST community has developed the Python Crop Simulation
Environment (PCSE) \citep{pcse_pcse_2025}, which provides a Python
implementation of WOFOST with a well-designed component framework similar to
PMF. Nevertheless, it still does not address model reuse across systems.

To address these limitations, we propose CROPRA, a Python-based framework for
unified runtime model reuse and orchestration across heterogeneous cropping
modeling systems.CROPRA adopts a non-intrusive design that enables models from
different systems to be invoked and composed without modifying the source code
of the original systems. Concretely, CROPRA loads the compiled models as
dynamic link libraries and invokes them directly from the Python-based
orchestrator, allowing the original Fortran, C\#, and other implementations to
be reused across systems. We use the term runtime reuse to denote a setting in
which all reuse operations-loading, invocation, and composition-occur within a
single process. Runtime reuse and orchestration enable rapid parameter
adjustment during simulation, supporting the dynamic interaction required by ML
training workflows. Its modular Contract mechanism separates system-specific
integration logic from the core orchestration functionality, making it easier
to extend the framework to additional cropping modeling systems. Its Python
implementation also supports integration with existing ML frameworks. Together,
these design choices provide a unified foundation for cross-system model
composition and the integration of process-based crop simulation with ML
workflows.

\section{Key Challenges}

Model reuse is a specific form of software reuse, a long-standing research area
in software engineering \citep{krueger_software_1992}. Traditional code-level
reuse often assumes that the reused code and the host application are
implemented in the same programming language \citep{jahanshahi_beyond_2025}.
With advances in web-based technologies, microservice-based software reuse has
also attracted considerable attention \citep{badampudi_large_2024}. In this
approach, software components operate as independently deployed services and
interact at runtime through defined interfaces.

CROPRA combines aspects of code-level reuse and service-oriented interaction.
Model orchestration draws on code-level reuse, while individual models are
exposed as independently callable units without modifying their original source
code. This interaction pattern is analogous to microservice-based reuse, but
all model invocations and interactions in CROPRA take place within a single
process rather than across independently deployed services. Realizing this
approach requires addressing several challenges, particularly architectural
mismatch and language interoperability.

\subsection{Architectural Mismatch}
\label{ssub:architecture-mismatch}

Architectural mismatch is a major barrier to software reuse
\citep{garlan_architectural_1995}. It arises when components embody conflicting
assumptions about the systems in which they operate. Such mismatches are
particularly relevant to cropping modeling systems, which differ in their
component organization, execution control, and management of simulation state.

Several established cropping modeling systems originated decades ago, and their
legacy architectures were not necessarily designed to support cross-system
model reuse. AquaCrop
\shortcites{busschaert_net_2022}\citep{busschaert_net_2022}, for example,
adopts a monolithic architecture in which some functions and models are tightly
coupled to the surrounding program, making individual models difficult to
extract and reuse independently. DSSAT has a more structured architecture that
facilitates the separation of some constituent models. Nevertheless, its use of
global variables to maintain intermediate simulation state complicates both
model decoupling and integration with other systems. Some crop-specific
implementations within DSSAT also retain characteristics of a monolithic
architecture.

Other frameworks, including APSIM Next Generation (APSIMX) and PCSE, adopt more
modular designs. The Plant Modelling Framework (PMF) in APSIM provides a
component-based approach to model composition, while APSIMX uses JSON files to
represent model configurations and simulation setups. However, modularity
within a system does not, by itself, ensure interoperability across systems.
These frameworks differ from DSSAT and AquaCrop in their architectural
assumptions and integration mechanisms. Even models with a common scientific
heritage, such as CERES-derived models used in APSIM and DSSAT, may differ in
their input/output interfaces and mechanisms for exchanging intermediate
simulation data. Cross-system coupling therefore requires explicit adaptation
of these interfaces and state-exchange mechanisms, rather than merely the reuse
of the underlying model formulations.

Addressing architectural mismatch therefore requires mechanisms to decouple
models from their host systems, a method to exchange intermediate state data
among heterogeneous models, and a higher level of abstraction over models to
support orchestration.

\subsection{Language Interoperability}
\label{ssec:language_interoperability}

Language interoperability constitutes a second central challenge for CROPRA. As
Table~\ref{tab:model_languages} illustrates, the target systems span several
implementation languages. Many long-established systems are written in Fortran,
whereas others rely on C++, C\#, or Python. CROPRA must therefore integrate
models implemented in heterogeneous languages without constraining them to a
common implementation language or requiring changes to their scientific code.

\begin{table}[htbp]
	\centering
	\caption{Implementation languages of agricultural modeling systems}
	\label{tab:model_languages}
	\begin{tabular}{ll}
		\toprule
		\textbf{System} & \textbf{Implementation Language} \\
		\midrule
		DSSAT           & Fortran                          \\
		APSIM/APSIMX    & C\#                              \\
		WOFOST          & Fortran                          \\
		PCSE            & Python                           \\
		ORYZA           & Fortran                          \\
		STICS           & Fortran                          \\
		AquaCrop        & Fortran / Python                 \\
		CropSyst        & C++                              \\
		CENTURY         & Fortran / C++                    \\
		SWAT            & Fortran                          \\
		MONICA          & C++                              \\
		SALUS           & Fortran 90                       \\
		\bottomrule
	\end{tabular}
\end{table}

Cross-language interoperability is a long-standing problem in software
engineering and programming-language research \citep{chisnall_challenge_2013}.
Programming languages differ in their calling conventions, data and type
representations, memory-management models, and runtime environments.
Reconciling these differences requires explicit interoperability mechanisms.
Existing approaches generally fall into three categories
\shortcites{grimmer_cross-language_2018}\citep{grimmer_cross-language_2018}:
(1) foreign function interfaces (FFIs), (2) inter-process communication (IPC)
and remote procedure calls (RPCs), and (3) multi-language runtimes.

IPC- and RPC-based approaches isolate components behind process boundaries and
require explicit service interfaces, data serialization, and communication
protocols. Although broadly applicable, these approaches are inconsistent with
CROPRA's objective of direct, single-process model reuse and may require
intrusive adaptation of existing models. Multi-language runtimes execute
multiple languages on a shared virtual machine (VM), but requiring legacy
systems or host applications to adopt a particular VM introduces additional
runtime and deployment constraints. Such runtimes may also provide incomplete
support for the native libraries on which scientific and machine-learning
software depends.

FFIs, by contrast, enable native functions to be invoked directly across
language boundaries within the same process. They are therefore more closely
aligned with CROPRA's requirements for efficient and non-intrusive model reuse.
This approach is well established in scientific computing. For example,
\texttt{numpy} provides \texttt{f2py}, which generates Python bindings for
Fortran routines and thereby facilitates the reuse of legacy scientific code.
Nevertheless, conventional FFI tools are typically designed for specific
language pairs and expose language-specific binding models. \texttt{f2py}, for
instance, addresses interoperability between Python and Fortran but does not
provide a unified mechanism for models implemented in C++, C\#, and other
languages. Differences in application binary interfaces, data layouts, type
systems, and memory ownership consequently remain visible to framework
developers and impede uniform model orchestration.

CROPRA therefore requires more than the direct adoption of an existing FFI
tool. It requires a dedicated FFI-based interoperability design that introduces
a unified model abstraction above language-specific bindings. This design must
standardize model invocation and state exchange, marshal data across language
boundaries, and manage model lifecycles while preserving the original model
implementations. By combining the direct, in-process invocation capabilities of
FFIs with a common interoperability layer, CROPRA can support cross-language
reuse and orchestration across heterogeneous cropping modeling systems without
resorting to process-level communication or source-to-source translation.

\section{Architecture Design and Key Implementation Mechanisms}

\begin{figure*}
	\centering
	\includegraphics[width=0.75\textwidth]{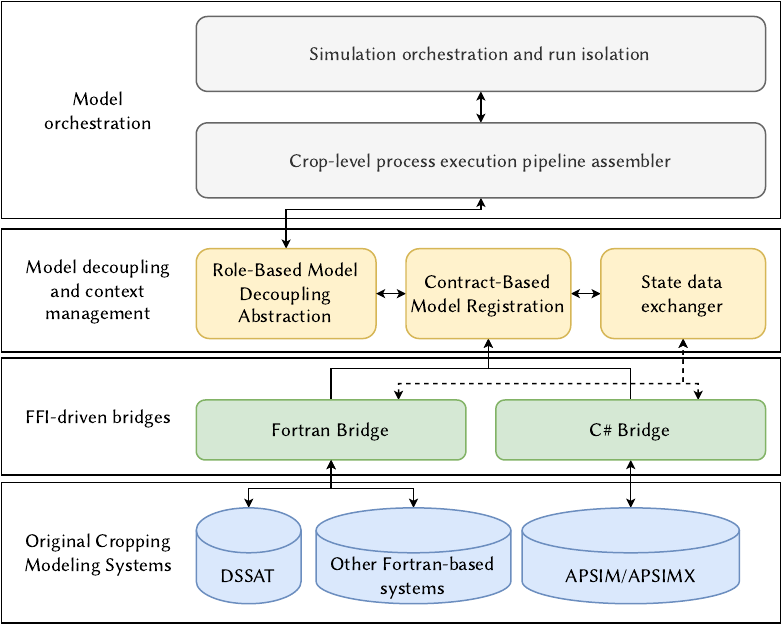}
	\caption{Overall architecture of CROPRA}\label{fig:arch-design}
\end{figure*}

The overall architecture of CROPRA is depicted in Figure~\ref{fig:arch-design}.
Unlike approaches that repackage legacy models as independently deployed
services, CROPRA retains them within a single host process and organizes the
system into four cooperating layers. First, a set of FFI-driven bridges exposes
models written in disparate languages as uniformly invocable units. Second, a
role-based model decoupling abstraction hides the heterogeneity of these units
behind a model-agnostic interface. Third, a state data exchanger mediates the
exchange of intermediate simulation state among heterogeneous models. Fourth, a
model orchestration layer, composed of contract-based model registration and a
crop-level process execution pipeline, schedules model execution while
isolating concurrent simulation runs. The remainder of this section details the
key design decisions and implementation mechanisms underlying these components.

\subsection{FFI-Driven Cross-Language Model Bridging}

To address the interoperability challenge in
Section~\ref{ssec:language_interoperability}, CROPRA mediates heterogeneous
model interaction through a shared Python host rather than direct bindings
between language pairs. Native routines are invoked through a C-compatible
application binary interface (ABI) using Python's \texttt{ctypes} module. This
supports C implementations directly and C++ implementations through
C-compatible wrappers. Fortran entry points use the \texttt{bind(c)} facilities
introduced in Fortran~2003, subject to the standard's interoperability
constraints \citep{isoiec_isoiec_2004, isoiec_isoiec_2023}. Python models
execute directly in the host, whereas C\# models require a separate .NET bridge
through \texttt{Python.NET} module.

The central design principle is to confine cross-language adaptation to the
model boundary. Adapters expose model entry points and reconcile argument
representations and calling conventions, keeping scientific computation
independent of the languages used by other models. The architectural emphasis
is therefore on separating interoperability concerns from the computational
core, rather than on the individual binding facilities.

Listing~\ref{code:call_dssat_pest} illustrates this boundary-level adaptation
with a C-interoperable wrapper for DSSAT's \texttt{PEST} routine. The wrapper
exposes a callable entry point while delegating the scientific computation to
the existing routine, separating cross-language invocation from model logic.
Through this binding label, the model becomes directly invocable from the
Python host as \texttt{dssat\_kernel\_pest} via \texttt{ctypes} during runtime,
while the original \texttt{PEST} routine is left unmodified. C\# models are
wrapped in an analogous manner: \texttt{Python.NET} mediates the transition
between the managed .NET runtime and the Python host, exposing managed model
entry points through the same boundary-level interface.

\begin{listing}
	\centering
	\begin{minipage}{0.8\textwidth}
		\begin{lstlisting}[language={[90]Fortran}]
subroutine dssat_kernel_pest(dynamic, status) bind(C, name="dssat_kernel_pest")
    integer(c_int), intent(in) :: dynamic
    integer(c_int), intent(out) :: status
    ! other codes ...
    call PEST(g_control, g_iswitch, &
      cer_arealf, cer_clw, cer_csw, cer_lagsd, cer_lngpeg, cer_nr2, cer_pgavl, &
      cer_phtim, cer_pltpop, cer_rtwto, cer_sla, cer_sldot, s_soilprop, &
      cer_ssdot, cer_stmwt, cer_topwt, cer_wlfdot, cer_wtlf, g_yrplt, &
      s_rlv, cer_sdno, cer_sheln, cer_swidot, &
      cer_vstage, cer_wshidt, cer_wtsd, cer_wtshe, &
      cer_asmdot, cer_disla, cer_npltd, cer_ppltd, &
      cer_sddes, cer_wlidot, cer_wridot, cer_wsidot, cer_sdwt)
    ! other codes ...
end subroutine dssat_kernel_pest
    \end{lstlisting}
	\end{minipage}
	\caption{C-interoperable wrapper for DSSAT's \texttt{PEST} routine}\label{code:call_dssat_pest}
\end{listing}

\subsection{Role- and Contract-Based Model Decoupling}

\begin{figure}
	\centering
	\includegraphics[width=.95\columnwidth]{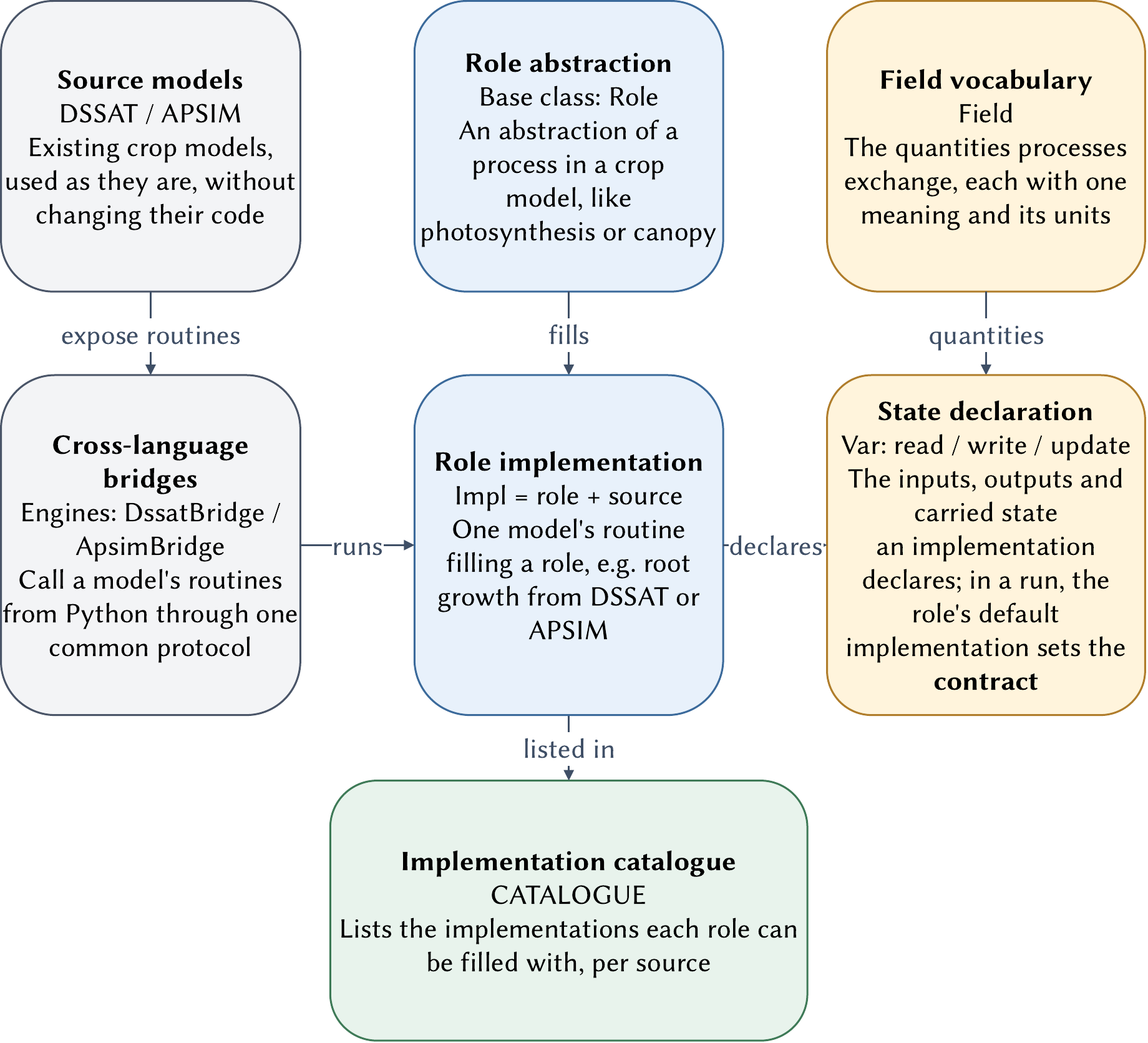}
	\caption{Role- and contract-based model decoupling design in CROPRA.}
	\label{fig:role-contract-decoupling}
\end{figure}

Cross-language bridges make heterogeneous model routines callable from the
Python host, but do not by themselves define how these routines participate in
a simulation workflow. CROPRA therefore introduces a role-based abstraction
that separates a model's functional responsibility from its source-specific
implementation, as illustrated in Figure~\ref{fig:role-contract-decoupling}.
The \texttt{Role} base class represents a simulation process, such as
\texttt{photosynthesis} or \texttt{canopy}, whereas \texttt{Impl} associates a
role with a concrete implementation from a source system. For example, a
root-growth role can be fulfilled by a routine from DSSAT or APSIM. The
selected source determines the underlying backend, whose routines are invoked
through bridge engines such as \texttt{DssatBridge} and \texttt{ApsimBridge}
using a common host-side protocol. This separation allows workflows to be
expressed in terms of functional roles while retaining the underlying
scientific routines.

To describe the data exchanged by these processes, CROPRA provides a shared
field vocabulary through \texttt{Field}. Each field identifies a quantity with
an explicit meaning and associated units. Implementations reference these
fields in their state declarations, expressed through \texttt{Var} with
\texttt{read}, \texttt{write}, or \texttt{update} access. These declarations
specify an implementation's inputs, outputs, and carried state, distinguishing
the meaning of an exchanged quantity from the way a particular implementation
accesses it.

Within a simulation run, the state declarations of the default implementation
for each role establish that role's interface contract. An alternative
implementation selected to fulfill the same role must satisfy this contract.
The contract thus makes the required data interface explicit without tying the
role to a particular source model. The role abstraction specifies which process
an implementation represents, while the contract specifies the data
requirements it must meet in the configured workflow.

Available implementations are registered in \texttt{CATALOGUE}, an
implementation catalogue that lists the alternatives for each role by source
system. The catalogue supports implementation selection for simulation
pipelines, whereas the interface contract defines the requirements for filling
a role within a particular run. Models from additional platforms can be
integrated by exposing their routines through a suitable bridge, providing the
corresponding role implementations and state declarations, and registering
those implementations in the catalogue.

\subsection{Pipeline-Based Model Orchestration and Context-Aware State Exchange}
\label{ssub:pipeline-design}

\begin{figure}
	\centering
	\includegraphics[width=0.90\columnwidth]{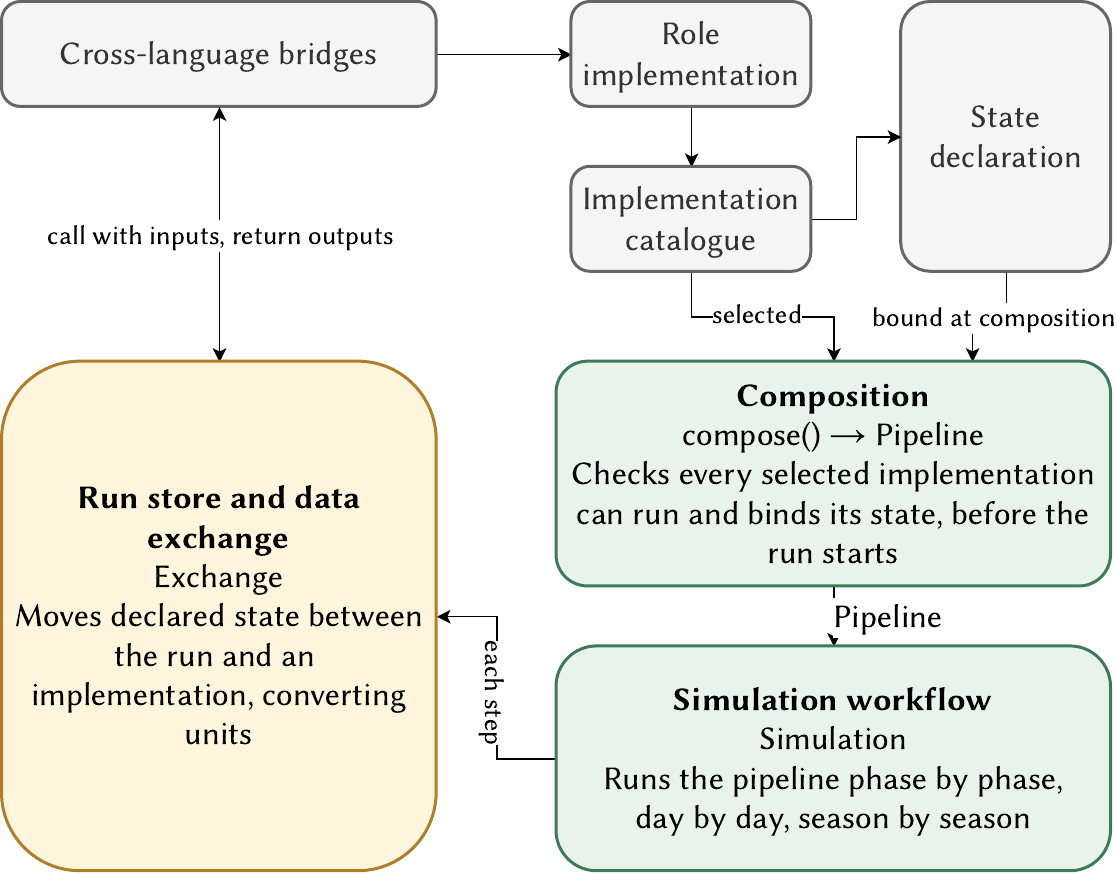}
	\caption{Pipeline-based model orchestration and context-aware state exchange
		in CROPRA.}
	\label{fig:context-and-state-exchanger}
\end{figure}

The role abstraction and implementation catalogue identify the model routines
available to a workflow, while their state declarations describe the data each
routine requires and produces. CROPRA combines these elements through a
pipeline-based orchestration mechanism that separates workflow composition from
simulation execution. As illustrated in
Figure~\ref{fig:context-and-state-exchanger}, composition produces an
executable pipeline before the run begins, whereas state exchange mediates
interactions with the selected implementations during execution.

The composition stage is implemented by \texttt{compose()}, which receives the
implementations selected from \texttt{CATALOGUE} together with their state
declarations. It checks that each selected implementation can execute in the
configured workflow and binds its declared state before returning a
\texttt{Pipeline}. This stage connects the implementation choices to the data
interfaces they require, establishing the state bindings used during the run.
The \texttt{Simulation} workflow then executes the resulting pipeline phase by
phase, day by day, and season by season. Implementation selection and state
binding are thus resolved during composition, while the simulation workflow
controls progression through the configured execution sequence.

At each execution step, \texttt{Exchange} mediates data transfer between the
run's state store and the active implementation. The store maintains the
simulation state, while the implementation's bound declarations determine the
quantities involved in the exchange. Declared inputs are transferred from the
store to the implementation, and returned outputs are transferred back to the
store for use by subsequent steps. These transfers include the required unit
conversions, complementing the explicit meanings and units provided by the
\texttt{Field} vocabulary. Native routines are invoked through the
cross-language bridges, which receive the prepared inputs and return the model
outputs to the exchange mechanism.

Context awareness in this design is grounded in the combination of the current
run's stored state and the active implementation's bound state declarations.
The \texttt{read}, \texttt{write}, and \texttt{update} declarations introduced
in the preceding subsection specify how an implementation participates in state
exchange, rather than requiring direct access to another model's internal
variables. This division of responsibilities keeps workflow progression in
\texttt{Simulation}, state transfer and unit conversion in \texttt{Exchange},
and language-specific invocation in the bridges. It thereby supports the
coupling of heterogeneous model implementations through explicit state
interfaces within a common simulation workflow.

\section{Example and Experiments}

\subsection{Simulation Pipeline Composition through Model Reuse}

\begin{listing}[htbp]
	\begin{lstlisting}[language=Python]
def compose(
    template: dict[int, tuple[type[Role], ...]],
    *,
    crop: str,
    selection: Selection | None = None,
    process_configs: dict[str, StepConfig] | None = None,
    sources: set[str] | None = None,
) -> Pipeline: 
        \end{lstlisting}
	\caption{Signature of the \texttt{compose} function}\label{code:def-of-compse}
\end{listing}

As described in Section~\ref{ssub:pipeline-design}, model reuse and
orchestration are implemented through \texttt{compose}, whose signature is
shown in Listing~\ref{code:def-of-compse}.

The phase template, \texttt{template}, specifies role invocation order during
initialization, rate calculation, integration, and output, preserving the
original crop-model driver's call sequence. The crop identifier, \texttt{crop},
determines the default implementations, model driver, and state store, and
distinguishes native from external implementations. The \texttt{selection}
parameter assigns alternatives to selected roles, including native routines,
process modules from other crops or model systems such as APSIM, and external
models conforming to the common step protocol. Unspecified roles retain their
defaults, while multiple implementations may be combined in layers. The
\texttt{process\_configs} parameter controls process activation and phase
restrictions, and \texttt{sources} identifies the backends available to the
run.

During composition, each role is resolved into an executable step, and its
implementation's \texttt{read}, \texttt{write}, and \texttt{update}
declarations are automatically bound to the run's state store, with unit
conversions and conversions between per-plant and per-area quantities. Before
execution, \texttt{compose} verifies that selected roles belong to the
template, required backends are available, and declared state variables have
corresponding entries in the run store. It also prohibits multiple steps from
writing to the same state variable within a phase, requires alternatives to
provide all outputs of their default counterparts, and ensures that selected
implementations execute in their assigned phases.

The resulting \texttt{Pipeline} contains phase-ordered execution steps and
their state-exchange bindings. Composition-time validation and binding avoid
repeated configuration checks during execution, ensuring that each substitution
either takes effect as specified or produces an explicit pre-execution error,
rather than being silently ignored.

Listing~\ref{code:example-of-compose} illustrates cross-model reuse using
\texttt{compose}. The DSSAT maize template is selected from
\texttt{CROP\_TEMPLATES}, a collection of predefined crop-specific pipeline
templates, and its default \texttt{canopy} implementation is replaced with the
corresponding APSIM implementation. A new crop workflow can likewise be defined
by a custom pipeline template. Listing~\ref{code:example-of-pipeline-template}
illustrates a pipeline template that specifies role execution order without
binding roles to particular backend implementations. Concrete implementations
are resolved by \texttt{compose} through the \texttt{selection} parameter, with
roles lacking explicit selections retaining their default DSSAT
implementations.

\begin{listing}[htbp]
	\begin{lstlisting}[language=Python]
from cropra import APSIM
from cropra.pipeline import compose
from cropra.crops.templates import CROP_TEMPLATES
corp = "maize"
pipeline = compose(CROP_TEMPLATES[crop], crop=crop,
        selection=[APSIM.CANOPY])
    \end{lstlisting}
	\caption{Composition of a DSSAT maize simulation pipeline with an APSIM canopy implementation}\label{code:example-of-compose}
\end{listing}

\begin{listing}[htbp]
	\begin{lstlisting}[language=Python]
TEMPLATE = {
    RUNINIT: (DevelopmentClock, Phenology, Growth,
        Canopy, RootGrowth, OutputGrowth,
        OutputNitrogen, OutputHarvest, Pest),
    SEASINIT: (Pest, DevelopmentClock, Phenology, 
        Growth, Canopy, RootGrowth, OutputGrowth,
        OutputNitrogen, OutputHarvest),
    RATE: (Pest,),
    INTEGR: (Pest, DevelopmentClock, Phenology,
        Growth, Canopy, RootGrowth, WaterUptake),
    OUTPUT: (Growth, Canopy, OutputGrowth,
        OutputNitrogen, OutputHarvest, Pest),
    SEASEND: (Growth, Canopy, OutputGrowth, 
        OutputNitrogen, OutputHarvest, Residue,
        ResidueReset),
}
    \end{lstlisting}
	\caption{Example pipeline template defining role execution order for each simulation phase}\label{code:example-of-pipeline-template}
\end{listing}

\subsection{Example of registering an new Role backend}

Within CROPRA, registering a model from another modeling system is conceptually
no different from registering a newly developed model: both use the same
role-based step interface. A step can either invoke an existing implementation
or execute newly written model logic, while following the same integration
procedure. This uniform interface makes registration and pipeline integration
straightforward in both cases. Listing~\ref{code:example-of-new-model}
illustrates this shared mechanism using \texttt{ToyRoots}, a simplified Python
implementation of the \texttt{RootGrowth} role. First, the model is defined as
a step class that declares its functional role, source identifier,
implementation name, and execution phases. Its \texttt{state} declarations
specify the quantities accessed through \texttt{READ}, \texttt{WRITE}, and
\texttt{UPDATE}, together with any required units. These declarations provide
the interface for state exchange and unit conversion. Setting
\texttt{replaces\_native=True} disables the corresponding native process, so
the replacement must supply all outputs required by the default role contract;
missing outputs are detected during pipeline composition.

The computational logic is then implemented in \texttt{run()}, which obtains
declared inputs through \texttt{context.inputs} and returns results through
\texttt{context.outputs}. In this example, thermal time drives root-depth
increments, while root length density decreases with soil depth. Finally, the
model is instantiated and selected as the implementation of its declared role
through \texttt{selection}. For simulation execution, the external model object
is also provided through \texttt{bridges}. This integration requires neither
framework modifications nor registration in the global implementation
catalogue: the custom model participates in the existing execution sequence,
while other roles retain their selected or default implementations. The example
demonstrates the integration mechanism rather than an agronomically validated
root-growth model.

\begin{listing}[htbp]
	\begin{lstlisting}[language=Python]
class ToyRoots:
    role = RootGrowth
    source = "toy"
    name = "toy:roots"
    phases = (INTEGR,)
    replaces_native = True
    state = (
        Var(ThermalTimeStep, READ),
        Var(LayerThickness, READ, units="cm"),
        Var(RootDepth, UPDATE, units="cm"),
        Var(RootLengthDensity, WRITE),
    )

    def run(self, context, phase):
        x = context.inputs(self)
        layers = x[LayerThickness]
        depth = min(x[RootDepth] + 0.12 * x[ThermalTimeStep], sum(layers))
        rlv, top = [], 0.0
        # Implement a new model directly, 
        # as shown below.
        # Alternatively, invoke an existing
        # model from a crop modeling
        # system to integrate it as a 
        # reusable role implementation.
        for dz in layers:
            mid = top + dz / 2
            rlv.append(2.5 * math.exp(-mid / 40.0) if mid < depth else 0.0)
            top += dz
        context.outputs(self, {RootDepth: depth, RootLengthDensity: rlv})

model = ToyRoots()
pipeline = compose(CROP_TEMPLATES[crop], crop=crop, selection={"toy": model})
    \end{lstlisting}
	\caption{Code for registering a new root model}\label{code:example-of-new-model}
\end{listing}

\subsection{Experimental Evaluation of Model Orchestration and Reuse}

\paragraph{Experimental design.}
The evaluation examines whether CROPRA preserves the behavior of an existing
model, supports reuse and composition across crop and model boundaries, and
what resource costs these capabilities incur.
Table~\ref{tab:experimental_configurations} defines the baseline,
single-module, and joint-replacement configurations. All replacement
experiments use DSSAT's \texttt{MAIZE} pipeline template under the same six
water and nitrogen treatments. APSIM modules retain their default parameters
without additional calibration. Grain yield and maximum leaf area index (LAIX)
characterize the resulting simulations, while execution time, peak resident
memory, and step-level exchange costs characterize the performance of the
reusable compositions.

\begin{table*}[t]
	\centering
	\caption{Experimental configurations for evaluating model orchestration
		and cross-model module reuse}
	\label{tab:experimental_configurations}
	\footnotesize
	\setlength{\tabcolsep}{2.5pt}
	\renewcommand{\arraystretch}{1.15}
	\begin{tabularx}{\textwidth}{@{} l >{\raggedright\arraybackslash}p{0.20\textwidth} >{\raggedright\arraybackslash}p{0.27\textwidth} >{\raggedright\arraybackslash}X @{}}
		\toprule
		\multicolumn{2}{c}{\textbf{Experimental configuration}}
		            & \multicolumn{2}{c}{\textbf{Module replacement and evaluation}}                                         \\
		\cmidrule(lr){1-2}\cmidrule(lr){3-4}
		\textbf{ID} & \textbf{Configuration}                                                   & \textbf{Module replacement}
		            & \textbf{Evaluation objective}                                                                          \\
		\midrule
		E01         & \texttt{original}                                                        & ---
		            & Establish the reference baseline using the unmodified DSSAT maize model,
		executed independently of CROPRA.                                                                                    \\
		E02         & \texttt{framework}                                                       & ---
		            & Assess orchestration fidelity using the default module implementations;
		outputs are expected to be byte-for-byte identical to E01.                                                           \\
		\addlinespace[3pt]
		E03         & \texttt{root\_near\_sorghum}
		            & Root $\leftarrow$ \texttt{sg\_rootgr}
		            & Assess root-module reuse from sorghum, a closely related C4 cereal
		within the CERES model family.                                                                                       \\
		E04         & \texttt{root\_far\_soybean}
		            & Root $\leftarrow$ \texttt{cg\_roots\_sb}
		            & Assess root-module reuse from soybean, a phylogenetically distant legume
		represented by CROPGRO.                                                                                              \\
		E05         & \texttt{root\_far\_rice}
		            & Root $\leftarrow$ \texttt{ri\_rootgr}
		            & Assess root-module reuse from rice, a flooded C3 crop with contrasting
		physiological and environmental assumptions.                                                                         \\
		E06         & \texttt{root\_apsim}
		            & Root $\leftarrow$ \texttt{apsim:root}
		            & Assess cross-framework reuse of the APSIM Maize root module through
		coroutine-based interoperability.                                                                                    \\
		E07         & \texttt{pair\_ceres\_cropgro}
		            & Phenology $\leftarrow$ \texttt{bs\_phenol};
		nitrogen uptake $\leftarrow$ \texttt{cg\_nuptak\_vb}
		            & Evaluate joint replacement of phenology and nitrogen uptake using
		CERES and CROPGRO modules.                                                                                           \\
		E08         & \texttt{pair\_ceres\_apsim}
		            & Root $\leftarrow$ \texttt{ml\_rootgr};
		water uptake $\leftarrow$ \texttt{apsim:root.water}
		            & Evaluate joint replacement of root growth and water uptake using
		CERES and APSIM modules.                                                                                             \\
		E09         & \texttt{pair\_cropgro\_apsim}
		            & Nitrogen uptake $\leftarrow$ \texttt{cg\_nuptak\_bn};
		photosynthesis $\leftarrow$ \texttt{apsim:photo}
		            & Evaluate joint replacement of nitrogen uptake and photosynthesis using
		CROPGRO and APSIM modules.                                                                                           \\
		E10         & \texttt{senes\_soybean}
		            & Senescence $\leftarrow$ \texttt{cg\_senes\_sb}
		            & Assess senescence-module reuse from soybean using the CROPGRO
		implementation.                                                                                                      \\
		\bottomrule
	\end{tabularx}

	\vspace{0.5em}
	\begin{minipage}{\textwidth}
		\footnotesize
		\textit{Notes:} $\leftarrow$ denotes replacement of the indicated role
		with the specified implementation; a dash indicates no replacement.
		The E01 reference command is
		\texttt{dscsm048 MZCER048 A UFGA8201.MZX}. Experiment IDs are used
		consistently in Tables~\ref{tab:yield_comparison}
		and~\ref{tab:laix_comparison}.
	\end{minipage}
\end{table*}

\paragraph{Value of model reuse and orchestration.}
Tables~\ref{tab:yield_comparison} and~\ref{tab:laix_comparison} first establish
a reference for evaluating reusable compositions. With all default
implementations retained, E02 reproduces E01 for every reported yield and LAIX
value across the six treatments; their shared RRMSE values are 9\% and 14\%,
respectively. This agreement supports the numerical fidelity of decomposing and
orchestrating the original model for the reported variables and test
conditions, providing a baseline for assessing replacement configurations.

The replacement configurations demonstrate how this reference workflow can be
extended without redefining its crop-level execution sequence. E03--E06 reuse
root routines from other DSSAT crops or APSIM, while E07--E09 combine
components from CERES, CROPGRO, and APSIM in pairs. Once the corresponding
bridges and state declarations are available, these alternatives can be
selected and composed within the same pipeline template. The resulting
simulations therefore demonstrate both role-level reuse and the orchestration
of multiple heterogeneous components, providing a common setting for comparing
hybrid models rather than requiring a separate crop-level workflow for each
combination.

This capability supports iterative testing of alternative module combinations
and the identification of configurations with improved simulation results. The
soybean senescence substitution (E10) reduces LAIX RMSE from 0.44 to
0.15~m$^2$~m$^{-2}$ and RRMSE from 14\% to 5\%, while yield RRMSE increases
from 9\% to 10\%. E09 likewise improves LAIX RRMSE to 13\% but increases yield
RRMSE to 31\%. These outcomes illustrate how reusing and replacing individual
process implementations can reveal promising alternatives for a particular
simulation objective. By changing role-level selections rather than rebuilding
the crop-level workflow, CROPRA supports rapid configuration of model variants
and systematic comparison of their effects across multiple outputs.

\begin{table*}[t]
	\centering
	\caption{Observed and simulated grain yields across configurations}
	\label{tab:yield_comparison}
	\footnotesize
	\setlength{\tabcolsep}{2.5pt}
	\renewcommand{\arraystretch}{1.15}
    \resizebox{\linewidth}{!}{%
    \begin{tabular}{@{}l*{9}{r}@{}}
		\toprule
		& \multicolumn{6}{c}{\textbf{Grain yield (kg ha$^{-1}$)}}
		& \multicolumn{3}{c}{\textbf{Error metrics}} \\
		\cmidrule(lr){2-7}\cmidrule(lr){8-10}
		\textbf{ID} & \textbf{T1} & \textbf{T2} & \textbf{T3}
		& \textbf{T4} & \textbf{T5} & \textbf{T6}
		& \textbf{RMSE} & \textbf{Mean bias} & \textbf{RRMSE (\%)} \\
		\midrule
		Observed & 5532 & 7201 & 14581 & 22001 & 12002 & 17146 & --- & --- & --- \\
		\midrule
		E01 & 6556 $(+19\%)$ & 7538 $(+5\%)$ & 14578 $(0\%)$ & 22454 $(+2\%)$ & 13458 $(+12\%)$ & 19234 $(+12\%)$ & 1144 & $+892$ & 9 \\
		E02 & 6556 $(+19\%)$ & 7538 $(+5\%)$ & 14578 $(0\%)$ & 22454 $(+2\%)$ & 13458 $(+12\%)$ & 19234 $(+12\%)$ & 1144 & $+892$ & 9 \\
		\addlinespace[3pt]
		E03 & 6570 $(+19\%)$ & 7318 $(+2\%)$ & 14628 $(0\%)$ & 22477 $(+2\%)$ & 13618 $(+13\%)$ & 19272 $(+12\%)$ & 1187 & $+903$ & 9 \\
		E04 & 7635 $(+38\%)$ & 8406 $(+17\%)$ & 14694 $(+1\%)$ & 22492 $(+2\%)$ & 14246 $(+19\%)$ & 20125 $(+17\%)$ & 1827 & $+1522$ & 14 \\
		E05 & 7929 $(+43\%)$ & 10692 $(+48\%)$ & 14809 $(+2\%)$ & 22515 $(+2\%)$ & 14294 $(+19\%)$ & 20947 $(+22\%)$ & 2515 & $+2120$ & 19 \\
		E06 & 13527 $(+145\%)$ & 17282 $(+140\%)$ & 14371 $(-1\%)$ & 20200 $(-8\%)$ & 14419 $(+20\%)$ & 20071 $(+17\%)$ & 5526 & $+3568$ & 42 \\
		E07 & 5143 $(-7\%)$ & 9183 $(+28\%)$ & 4490 $(-69\%)$ & 11962 $(-46\%)$ & 4096 $(-66\%)$ & 10315 $(-40\%)$ & 7256 & $-5546$ & 55 \\
		E08 & 13599 $(+146\%)$ & 22498 $(+212\%)$ & 14604 $(0\%)$ & 22258 $(+1\%)$ & 14632 $(+22\%)$ & 22296 $(+30\%)$ & 7445 & $+5237$ & 57 \\
		E09 & 12061 $(+118\%)$ & 11103 $(+54\%)$ & 17428 $(+20\%)$ & 18111 $(-18\%)$ & 14983 $(+25\%)$ & 14102 $(-18\%)$ & 4067 & $+1554$ & 31 \\
		E10 & 6608 $(+19\%)$ & 7675 $(+7\%)$ & 15733 $(+8\%)$ & 22229 $(+1\%)$ & 14140 $(+18\%)$ & 18877 $(+10\%)$ & 1312 & $+1133$ & 10 \\
		\bottomrule
	\end{tabular}%
    }

	\vspace{0.5em}
	\begin{minipage}{\textwidth}
		\footnotesize
		\textit{Treatments:} T1 and T2 denote rainfed conditions with low and high
		nitrogen supply, respectively; T3 and T4 denote irrigated conditions with
		low and high nitrogen supply; T5 and T6 denote vegetative-stage water
		stress with low and high nitrogen supply.
		\textit{Notes:} Observed yields are obtained from \texttt{UFGA8201.MZA}.
		Parenthetical values indicate percentage deviations from the corresponding
		observations, rounded to whole percentages. RMSE denotes root mean square
		error, and RRMSE denotes relative RMSE. Grain yield, RMSE, and mean bias
		are expressed in kg ha$^{-1}$. Positive deviations and mean bias indicate
		overestimation; negative values indicate underestimation.
	\end{minipage}
\end{table*}

\begin{table*}[t]
	\centering
	\caption{Observed and simulated maximum leaf area index across configurations}
	\label{tab:laix_comparison}
	\footnotesize
	\setlength{\tabcolsep}{2.5pt}
	\renewcommand{\arraystretch}{1.15}
	\resizebox{\linewidth}{!}{%
    \begin{tabular}{@{}l*{9}{r}@{}}
		\toprule
		& \multicolumn{6}{c}{\textbf{Maximum leaf area index (m$^2$ m$^{-2}$)}}
		& \multicolumn{3}{c}{\textbf{Error metrics}} \\
		\cmidrule(lr){2-7}\cmidrule(lr){8-10}
		\textbf{ID} & \textbf{T1} & \textbf{T2} & \textbf{T3}
		& \textbf{T4} & \textbf{T5} & \textbf{T6}
		& \textbf{RMSE} & \textbf{Mean bias} & \textbf{RRMSE (\%)} \\
		\midrule
		Observed & 2.26 & 2.84 & 3.26 & 4.09 & 2.76 & 3.70 & --- & --- & --- \\
		\midrule
		E01 & 2.00 $(-12\%)$ & 3.30 $(+16\%)$ & 2.50 $(-23\%)$ & 4.50 $(+10\%)$ & 2.50 $(-9\%)$ & 4.00 $(+8\%)$ & 0.44 & $-0.02$ & 14 \\
		E02 & 2.00 $(-12\%)$ & 3.30 $(+16\%)$ & 2.50 $(-23\%)$ & 4.50 $(+10\%)$ & 2.50 $(-9\%)$ & 4.00 $(+8\%)$ & 0.44 & $-0.02$ & 14 \\
		\addlinespace[3pt]
		E03 & 2.00 $(-12\%)$ & 3.30 $(+16\%)$ & 2.50 $(-23\%)$ & 4.50 $(+10\%)$ & 2.50 $(-9\%)$ & 4.10 $(+11\%)$ & 0.46 & 0.00 & 14 \\
		E04 & 2.00 $(-12\%)$ & 3.40 $(+20\%)$ & 2.50 $(-23\%)$ & 4.60 $(+12\%)$ & 2.50 $(-9\%)$ & 4.10 $(+11\%)$ & 0.49 & $+0.03$ & 16 \\
		E05 & 2.10 $(-7\%)$ & 3.70 $(+30\%)$ & 2.50 $(-23\%)$ & 4.60 $(+12\%)$ & 2.50 $(-9\%)$ & 4.30 $(+16\%)$ & 0.58 & $+0.13$ & 18 \\
		E06 & 2.00 $(-12\%)$ & 3.30 $(+16\%)$ & 2.40 $(-26\%)$ & 3.70 $(-10\%)$ & 2.40 $(-13\%)$ & 3.60 $(-3\%)$ & 0.47 & $-0.25$ & 15 \\
		E07 & 0.50 $(-78\%)$ & 2.10 $(-26\%)$ & 0.50 $(-85\%)$ & 2.50 $(-39\%)$ & 0.50 $(-82\%)$ & 2.50 $(-32\%)$ & 1.84 & $-1.72$ & 58 \\
		E08 & 2.10 $(-7\%)$ & 4.40 $(+55\%)$ & 2.50 $(-23\%)$ & 4.60 $(+12\%)$ & 2.50 $(-9\%)$ & 4.60 $(+24\%)$ & 0.83 & $+0.30$ & 26 \\
		E09 & 2.40 $(+6\%)$ & 2.90 $(+2\%)$ & 2.40 $(-26\%)$ & 4.10 $(0\%)$ & 2.40 $(-13\%)$ & 3.50 $(-5\%)$ & 0.39 & $-0.20$ & 13 \\
		E10 & 2.30 $(+2\%)$ & 3.10 $(+9\%)$ & 3.00 $(-8\%)$ & 4.10 $(0\%)$ & 2.80 $(+1\%)$ & 3.70 $(0\%)$ & 0.15 & $+0.02$ & 5 \\
		\bottomrule
	\end{tabular}%
    }

	\vspace{0.5em}
	\begin{minipage}{\textwidth}
		\footnotesize
		\textit{Notes:} LAIX denotes maximum leaf area index. LAIX, RMSE, and mean
		bias are expressed in m$^2$ m$^{-2}$. Treatment definitions, the source of
		observations, and conventions for error metrics, percentage deviations,
		and bias signs are as specified in Table~\ref{tab:yield_comparison}.
	\end{minipage}
\end{table*}

\begin{figure*}[t]
	\centering
	\begin{subfigure}[t]{0.48\textwidth}
		\centering
		\includegraphics[width=\linewidth,height=0.84\linewidth,keepaspectratio]{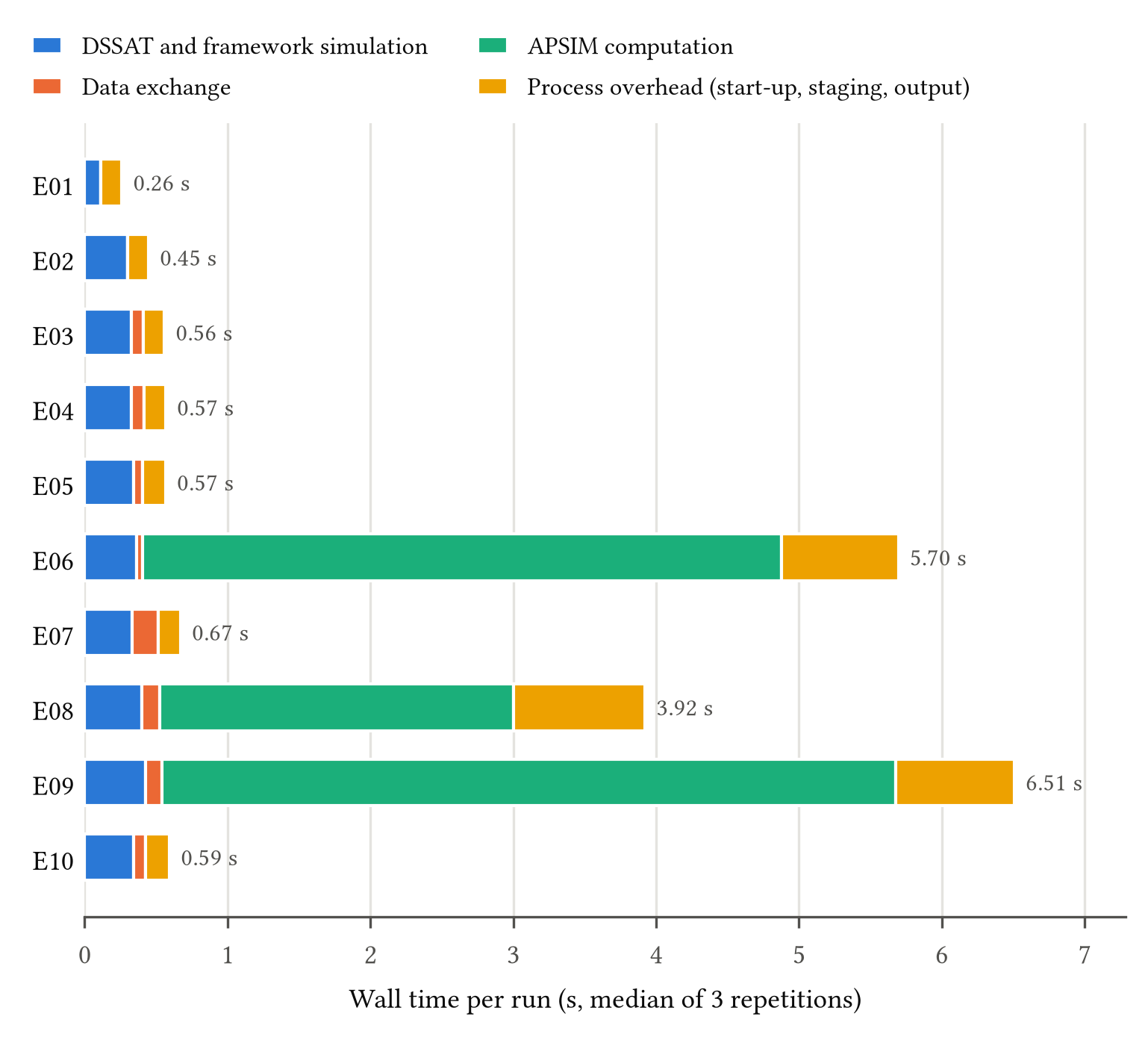}
		\caption{Execution time and component breakdown}
		\label{fig:execution-time}
	\end{subfigure}
	\hfill
	\begin{subfigure}[t]{0.48\textwidth}
		\centering
		\includegraphics[width=\linewidth,height=0.84\linewidth,keepaspectratio]{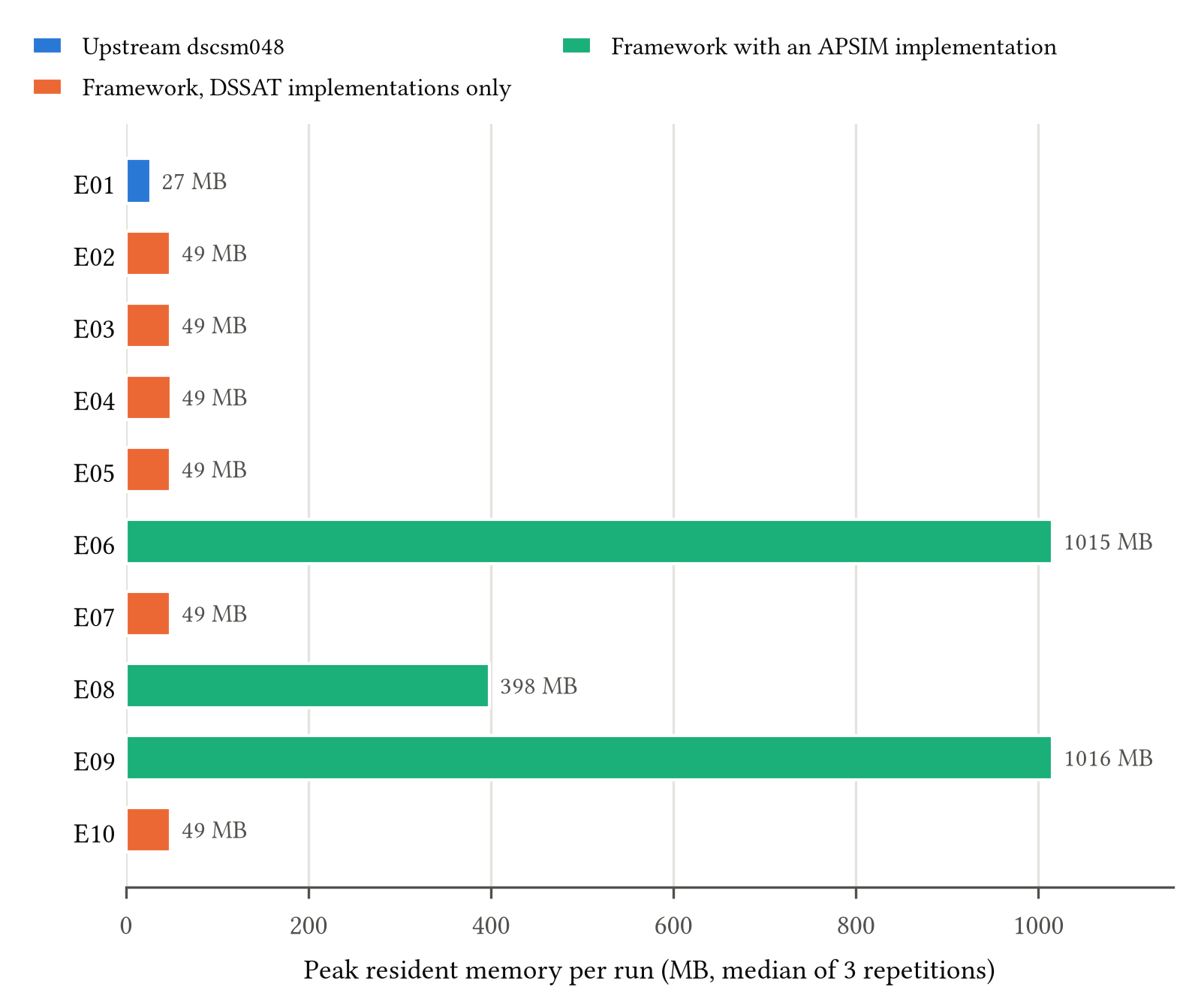}
		\caption{Peak resident memory per run}
		\label{fig:peak-memory}
	\end{subfigure}

	\medskip
	\caption{Runtime and memory usage across configurations}
	\label{fig:performance-evaluation}
\end{figure*}

\paragraph{Performance costs of reusable composition.}
Figure~\ref{fig:performance-evaluation} reports wall time and peak resident
memory per run, using medians of three repetitions. In
Figure~\ref{fig:execution-time}, E02 takes 0.45~s compared with 0.26~s for E01,
while native-only replacements (E03--E05, E07, and E10) take 0.56--0.67~s. The
stacked breakdown distinguishes data exchange from DSSAT and framework
simulation, APSIM computation, and process overhead associated with start-up,
staging, and output. Exchange is therefore an identifiable cost of reusable
composition, but the 0.19~s difference between E01 and E02 represents an
aggregate execution cost rather than exchange overhead alone.

The APSIM-backed configurations E06, E08, and E09 require 5.70, 3.92, and
6.51~s, respectively. Their execution times are dominated by APSIM computation,
with additional process overhead, whereas the measured exchange component is
relatively small. These results indicate that the cost of cross-system reuse
depends not only on transferring state between components but also on the
computational and runtime requirements of the selected backend.

Figure~\ref{fig:peak-memory} shows a distinct memory cost. E01 peaks at 27~MB,
while E02 and all native-only replacement configurations peak at 49~MB. E06,
E08, and E09 reach 1015, 398, and 1016~MB, respectively, highlighting the
larger footprint associated with hosting the .NET-based APSIM backend. These
whole-run peaks include the managed runtime, model state, and other backend
allocations; they do not isolate the memory required by state exchange or by
the .NET runtime alone.

\paragraph{Implications for model reuse and orchestration.}
Taken together, the experiments highlight CROPRA's value in supporting rapid
configuration and comparative testing of model combinations. Existing routines
can be reused, replaced, and jointly orchestrated within a common pipeline,
allowing alternative configurations to be explored without redefining the
crop-level execution sequence. Such exploration can identify combinations that
improve the simulation of selected processes or outputs, as illustrated by the
LAIX improvement in E10. Model reuse thus provides a route to discovering
promising configurations, while orchestration makes them executable and
comparable under consistent experimental conditions. This opportunity comes
with measurable costs: data exchange between coupled components and the
additional execution time and memory requirements of .NET-based backends.
CROPRA therefore supports iterative model refinement in which candidate
combinations are assessed for both simulation quality and computational cost.

\subsection{Evaluation of Synergy between CROPRA and Machine Learning}

\begin{table*}[htbp]
	\centering
	\caption{Composite relative error of the coupled maize simulations before and after calibrating the APSIM cultivar. Lower is better. Training treatments: 1, 3, 4, 6; held-out treatments: 2, 5.}
	\label{tab:apsim-calibration}
	\begin{tabular}{lcccccc}
		\toprule
		                                & \multicolumn{3}{c}{Training} & \multicolumn{3}{c}{Held-out}                                                                             \\
		\cmidrule(lr){2-4} \cmidrule(lr){5-7}
		Configuration                   & Default                      & Calibrated                   & Change             & Default        & Calibrated     & Change             \\
		\midrule
		DSSAT only (E02, reference)     & 0.181                        & --                           & --                 & 0.286          & --             & --                 \\
		\midrule
		APSIM assimilation              & 0.315                        & 0.223                        & $-29\%$            & 0.464          & 0.363          & $-22\%$            \\
		APSIM canopy                    & 0.214                        & 0.206                        & $-4\%$             & 0.331          & 0.319          & $-4\%$             \\
		APSIM root growth               & 0.314                        & 0.191                        & $-39\%$            & 0.734          & 0.286          & $-61\%$            \\
		APSIM water uptake              & 0.366                        & 0.366                        & $0\%$              & 1.123          & 1.123          & $0\%$              \\
		APSIM N uptake                  & 0.213                        & 0.213                        & $0\%$              & 0.272          & 0.272          & $0\%$              \\
		\midrule
		\textbf{Mean of APSIM channels} & \textbf{0.284}               & \textbf{0.240}               & $\mathbf{-15.6\%}$ & \textbf{0.585} & \textbf{0.473} & $\mathbf{-19.2\%}$ \\
		\bottomrule
	\end{tabular}
\end{table*}

To evaluate CROPRA's collaboration with machine learning, we constructed a
surrogate-assisted Bayesian optimization workflow for APSIM maize cultivar
calibration. This experiment used calibration as a case study of linking
learning-based analysis with CROPRA's reusable model composition and execution
facilities. Eleven parameters related to phenology, grain characteristics,
radiation use efficiency, leaf area, root processes, and nitrogen uptake were
considered. Treatments 1, 3, 4, and 6 of the UFGA8201 experiment formed the
training set; treatments 2 and 5 were reserved for independent validation.

The learning procedure combined initial sampling, surrogate modeling, parameter
screening, and sequential optimization. Latin hypercube sampling generated 120
initial parameter sets, each evaluated through an actual simulation. Gaussian
process regression then approximated the composite relative error objective.
Automatic relevance determination (ARD) length scales guided the identification
of sensitive parameters, with insensitive parameters fixed at their defaults.
Batch Bayesian optimization used expected improvement (EI) as the acquisition
function to select subsequent candidates, followed by simulation-based
verification of the best combination found. The procedure involved 162
evaluations in total. Five-fold cross-validation assessed the surrogate model,
yielding $R^2 = 0.924$; this statistic characterizes the error surrogate rather
than crop-prediction accuracy.

CROPRA connected this learning procedure to executable hybrid models. Each
parameter evaluation used a coupled configuration with DSSAT maize as the base
model and an APSIM implementation assigned to the assimilation, canopy,
root-growth, water-uptake, or nitrogen-uptake role. The framework handled
bidirectional state exchange and unit conversion from the implementations'
state declarations, while the cultivar override interface,
\texttt{ApsimCultivar}, supplied candidate parameters to the APSIM engine.
Treatment-specific irrigation and fertilization templates maintained the
experimental management conditions. Consequently, parameter search evaluated
APSIM components in the DSSAT-based compositions in which they were used,
rather than calibrating APSIM in isolation.

This separation of learning and execution supported automated experimentation
across parameter candidates and module choices. Library-image isolation
prevented interference among parallel evaluations in separate processes and
supported reproducibility at the bit level. Composition-time consistency checks
ensured that a configuration either took effect or raised an explicit error.
Together, these facilities provided a consistent execution layer for the
optimization loop without requiring a separate crop-level driver or
state-transfer implementation for each hybrid configuration.

Table~\ref{tab:apsim-calibration} summarizes the default and calibrated coupled
configurations on the training and held-out treatments. The mean composite
relative error across APSIM configurations changed from 0.284 to 0.240 on the
training treatments (a 15.6\% reduction) and from 0.585 to 0.473 on the
held-out treatments (a 19.2\% reduction). Responses varied by role: held-out
error decreased by 61\% for root growth and 22\% for assimilation, whereas
water and nitrogen uptake remained unchanged. These contrasting responses
illustrate how a common learning-assisted workflow can evaluate parameter
updates across different module couplings and distinguish responsive
configurations from those unchanged by the tested calibration. The emphasis is
on executing and comparing these alternatives under a shared protocol, rather
than on ranking crop-model accuracy.

The experiment demonstrates CROPRA's capacity to connect reusable process-based
model components with machine learning-assisted workflows. The framework
provides consistent infrastructure for composing, executing, and comparing
hybrid models, allowing learning methods to work with coupled-simulation
outputs under a shared experimental setup. Cultivar calibration serves as one
demonstration of this collaboration; the broader value lies in supporting
data-driven experimentation, comparative evaluation of model compositions, and
iterative refinement of existing simulation components.

\section{Discussion}

\subsection{From Runtime Reuse to Community-Wide Interoperability}

Through its non-intrusive design, CROPRA demonstrates the feasibility of
runtime model reuse and orchestration across crop modeling systems without
modifying their upstream source code, enabling existing model components to
execute within a common framework. Nevertheless, this approach does not fully
resolve the architectural mismatch discussed in
Section~\ref{ssub:architecture-mismatch}. Some process implementations in DSSAT
retain a monolithic structure similar to that of AquaCrop, limiting the
granularity of component reuse. Consequently, achieving finer-grained reuse
will require source-level modifications, including selective refactoring or
rewriting of tightly coupled DSSAT routines.

To guide such refactoring toward community-wide interoperability, the crop
modeling community may consider establishing a standardization framework with
shared specifications analogous to the Portable Operating System Interface
(POSIX). These specifications should establish common definitions of simulation
lifecycles, functional roles, process boundaries, and state-variable semantics,
while accommodating diverse scientific formulations. Existing initiatives,
including the Basic Model Interface \citep{huttonBasicModelInterface2020},
Crop2ML \citep{midingoyiCrop2MLOpensourceMultilanguage2021}, and CROPRA,
provide relevant foundations for this effort. However, establishing shared
definitions and compatibility requirements requires coordinated collaboration
and consensus across crop modeling communities.

Complementing these shared specifications, community-level infrastructure may
help translate interoperability into practical model reuse. The crop modeling
community could consider a dedicated platform for sharing reusable model
components, analogous in function to the Python Package Index (PyPI), the npm
registry for Node.js, or Hugging Face in the AI community. Such a platform
could support component discovery, distribution, versioning, and dependency
management, while providing documentation of interfaces, scientific
assumptions, and validation results. By linking shared specifications to
accessible and maintained implementations, this infrastructure could facilitate
the adoption, composition, and collaborative maintenance of reusable crop model
components.

\subsection{Opportunities and Limits of LLM-Assisted Model Reuse}

The emergence of large language models (LLMs) offers new opportunities for crop
model reuse, particularly at compile time. By assisting with the translation of
model implementations across programming languages, LLMs may substantially
reduce the engineering effort required to adapt existing models to different
modeling systems. They may also assist with interface adaptation, build
configuration, and other labor-intensive engineering tasks. LLMs were used to
assist with the implementation of selected portions of the CROPRA codebase,
illustrating their practical utility as development tools. Such assistance,
however, does not by itself ensure that translated or adapted code preserves
the scientific behavior of the original model.

Despite these opportunities, current research and engineering practice raise
concerns about the suitability of LLMs for long-term software maintenance and
systematic reuse \citep{mikkonenSoftwareReuseGenerative2025}. LLMs can favor
generating new implementations over identifying and reusing existing code,
potentially introducing duplicated functionality and additional maintenance
burdens \shortcites{huang_more_2026} \citep{huang_more_2026}. In large,
evolving projects, they may also struggle to account for implementation details
and maintain consistency with the overall software architecture. Locally
plausible changes can therefore undermine component boundaries, introduce
inconsistent abstractions, and make subsequent maintenance more difficult.
These limitations remain relevant to both the design of reusable frameworks and
the effective use of their existing components. Accordingly, the ability to
generate or translate code does not necessarily imply the ability to design,
use, and maintain a coherent reuse framework; architectural oversight and
sustained developer involvement remain important.

\section{Conclusion}

This study presented CROPRA, a Python-based framework for non-intrusive runtime
model reuse and orchestration across heterogeneous crop modeling systems.
Cross-language bridges, role-based contracts, and explicit state exchange
enable existing scientific implementations to be composed within a common
workflow. Experiments reproduced the reported DSSAT baseline outputs and
demonstrated cross-crop and DSSAT--APSIM component reuse. A machine
learning-assisted calibration workflow further reduced mean held-out composite
error across the tested hybrid configurations by 19.2\%. These results provide
a practical basis for comparative model composition and learning-assisted
refinement, although technical interoperability does not guarantee improved
predictive accuracy and incurs configuration-dependent computational costs.
Further progress may involve finer-grained refactoring, shared community
specifications, and infrastructure for distributing and maintaining reusable
components.

\bibliographystyle{unsrt}  
\bibliography{template}  %

@article{brownPlantModellingFramework2014,
	title = {Plant {Modelling} {Framework}: {Software} for building and running crop models on the {APSIM} platform},
	volume = {62},
	issn = {1364-8152},
	url = {https://www.sciencedirect.com/science/article/pii/S1364815214002588},
	doi = {10.1016/j.envsoft.2014.09.005},
	urldate = {2025-02-08},
	journal = {Environmental Modelling \& Software},
	author = {Brown, Hamish E. and Huth, Neil I. and Holzworth, Dean P. and Teixeira, Edmar I. and Zyskowski, Rob F. and Hargreaves, John N. G. and Moot, Derrick J.},
	month = dec,
	year = {2014},
	pages = {385--398},
}

@article{chuEndtoendModelRice2020,
	title = {An end-to-end model for rice yield prediction using deep learning fusion},
	volume = {174},
	issn = {01681699},
	url = {https://linkinghub.elsevier.com/retrieve/pii/S0168169920300314},
	doi = {10.1016/j.compag.2020.105471},
	language = {en},
	urldate = {2021-12-13},
	journal = {Computers and Electronics in Agriculture},
	author = {Chu, Zheng and Yu, Jiong},
	month = jul,
	year = {2020},
	pages = {105471},
}

@article{jonesDSSATCroppingSystem2003,
	title = {The {DSSAT} cropping system model},
	volume = {18},
	issn = {11610301},
	url = {https://linkinghub.elsevier.com/retrieve/pii/S1161030102001077},
	doi = {10.1016/S1161-0301(02)00107-7},
	language = {en},
	number = {3-4},
	urldate = {2021-03-08},
	journal = {European Journal of Agronomy},
	author = {Jones, J.W and Hoogenboom, G and Porter, C.H and Boote, K.J and Batchelor, W.D and Hunt, L.A and Wilkens, P.W and Singh, U and Gijsman, A.J and Ritchie, J.T},
	month = jan,
	year = {2003},
	pages = {235--265},
}

@article{markEthicsUsingAI2019,
	title = {Ethics of {Using} {AI} and {Big} {Data} in {Agriculture}: {The} {Case} of a {Large} {Agriculture} {Multinational}},
	volume = {2},
	issn = {2515-8562},
	url = {https://www.sciencedirect.com/science/article/pii/S2515856220300110},
	doi = {10.29297/orbit.v2i2.109},
	language = {en},
	number = {2},
	urldate = {2021-09-06},
	journal = {The ORBIT Journal},
	author = {Mark, Ryan},
	month = jan,
	year = {2019},
	pages = {1--27},
}

@article{barbosaModelingYieldResponse2020,
	title = {Modeling yield response to crop management using convolutional neural networks},
	volume = {170},
	issn = {0168-1699},
	url = {https://www.sciencedirect.com/science/article/pii/S0168169919308543},
	doi = {10.1016/j.compag.2019.105197},
	language = {en},
	urldate = {2021-09-06},
	journal = {Computers and Electronics in Agriculture},
	author = {Barbosa, Alexandre and Trevisan, Rodrigo and Hovakimyan, Naira and Martin, Nicolas F.},
	month = mar,
	year = {2020},
	pages = {105197},
}

@article{holzworthAgriculturalProductionSystems2015,
	title = {Agricultural production systems modelling and software: {Current} status and future prospects},
	volume = {72},
	issn = {1364-8152},
	url = {https://www.sciencedirect.com/science/article/pii/S1364815214003703},
	doi = {10.1016/j.envsoft.2014.12.013},
	urldate = {2025-09-10},
	journal = {Environmental Modelling \& Software},
	author = {Holzworth, Dean P. and Snow, Val and Janssen, Sander and Athanasiadis, Ioannis N. and Donatelli, Marcello and Hoogenboom, Gerrit and White, Jeffrey W. and Thorburn, Peter},
	month = oct,
	year = {2015},
	pages = {276--286},
}

@article{rosenzweigAgriculturalModelIntercomparison2013,
	series = {Agricultural prediction using climate model ensembles},
	title = {The {Agricultural} {Model} {Intercomparison} and {Improvement} {Project} ({AgMIP}): {Protocols} and pilot studies},
	volume = {170},
	issn = {0168-1923},
	url = {https://www.sciencedirect.com/science/article/pii/S0168192312002857},
	doi = {10.1016/j.agrformet.2012.09.011},
	urldate = {2025-09-12},
	journal = {Agricultural and Forest Meteorology},
	author = {Rosenzweig, C. and Jones, J. W. and Hatfield, J. L. and Ruane, A. C. and Boote, K. J. and Thorburn, P. and Antle, J. M. and Nelson, G. C. and Porter, C. and Janssen, S. and Asseng, S. and Basso, B. and Ewert, F. and Wallach, D. and Baigorria, G. and Winter, J. M.},
	month = mar,
	year = {2013},
	pages = {166--182},
}

@article{liViSTUbiquitousModel2023,
	title = {{ViST}: {A} {Ubiquitous} {Model} with {Multimodal} {Fusion} for {Crop} {Growth} {Prediction}},
	volume = {20},
	issn = {1550-4859},
	url = {https://dl.acm.org/doi/10.1145/3627707},
	doi = {10.1145/3627707},
	number = {1},
	urldate = {2025-09-24},
	journal = {ACM Trans. Sen. Netw.},
	author = {Li, Junsheng and Wang, Ling and Liu, Jie and Tang, Jinshan},
	month = dec,
	year = {2023},
	pages = {23:1--23:23},
}

@article{midingoyiCropModelingFrameworks2023,
	title = {Crop modeling frameworks interoperability through bidirectional source code transformation},
	volume = {168},
	issn = {1364-8152},
	url = {https://www.sciencedirect.com/science/article/pii/S1364815223001767},
	doi = {10.1016/j.envsoft.2023.105790},
	urldate = {2025-09-25},
	journal = {Environmental Modelling \& Software},
	author = {Midingoyi, Cyrille Ahmed and Pradal, Christophe and Enders, Andreas and Fumagalli, Davide and Lecharpentier, Patrice and Raynal, Hélène and Donatelli, Marcello and Fanchini, Davide and Athanasiadis, Ioannis N. and Porter, Cheryl and Hoogenboom, Gerrit and Oliveira, F. A. A. and Holzworth, Dean and Martre, Pierre},
	month = oct,
	year = {2023},
	pages = {105790},
}

@article{midingoyiCrop2MLOpensourceMultilanguage2021,
	title = {{Crop2ML}: {An} open-source multi-language modeling framework for the exchange and reuse of crop model components},
	volume = {142},
	issn = {1364-8152},
	url = {https://www.sciencedirect.com/science/article/pii/S1364815221000980},
	doi = {10.1016/j.envsoft.2021.105055},
	urldate = {2025-09-25},
	journal = {Environmental Modelling \& Software},
	author = {Midingoyi, Cyrille Ahmed and Pradal, Christophe and Enders, Andreas and Fumagalli, Davide and Raynal, Hélène and Donatelli, Marcello and Athanasiadis, Ioannis N. and Porter, Cheryl and Hoogenboom, Gerrit and Holzworth, Dean and Garcia, Frédérick and Thorburn, Peter and Martre, Pierre},
	month = aug,
	year = {2021},
	pages = {105055},
}

@article{holzworthAPSIMEvolutionNew2014,
	title = {{APSIM} – {Evolution} towards a new generation of agricultural systems simulation},
	volume = {62},
	issn = {13648152},
	url = {https://linkinghub.elsevier.com/retrieve/pii/S1364815214002102},
	doi = {10.1016/j.envsoft.2014.07.009},
	language = {en},
	urldate = {2026-08-24},
	journal = {Environmental Modelling \& Software},
	author = {Holzworth, Dean P. and Huth, Neil I. and deVoil, Peter G. and Zurcher, Eric J. and Herrmann, Neville I. and McLean, Greg and Chenu, Karine and Van Oosterom, Erik J. and Snow, Val and Murphy, Chris and Moore, Andrew D. and Brown, Hamish and Whish, Jeremy P.M. and Verrall, Shaun and Fainges, Justin and Bell, Lindsay W. and Peake, Allan S. and Poulton, Perry L. and Hochman, Zvi and Thorburn, Peter J. and Gaydon, Donald S. and Dalgliesh, Neal P. and Rodriguez, Daniel and Cox, Howard and Chapman, Scott and Doherty, Alastair and Teixeira, Edmar and Sharp, Joanna and Cichota, Rogerio and Vogeler, Iris and Li, Frank Y. and Wang, Enli and Hammer, Graeme L. and Robertson, Michael J. and Dimes, John P. and Whitbread, Anthony M. and Hunt, James and Van Rees, Harm and McClelland, Tim and Carberry, Peter S. and Hargreaves, John N.G. and MacLeod, Neil and McDonald, Cam and Harsdorf, Justin and Wedgwood, Sara and Keating, Brian A.},
	month = dec,
	year = {2014},
	pages = {327--350},
}

@article{langYggdrasilPythonPackage2019,
	title = {yggdrasil: a {Python} package for integrating computational models across languages and scales},
	volume = {1},
	issn = {2517-5025},
	url = {https://doi.org/10.1093/insilicoplants/diz001},
	doi = {10.1093/insilicoplants/diz001},
	number = {1},
	urldate = {2026-08-31},
	journal = {in silico Plants},
	author = {Lang, Meagan},
	month = jan,
	year = {2019},
	pages = {diz001},
}

@inproceedings{mikkonenSoftwareReuseGenerative2025,
	address = {New York, NY, USA},
	series = {Internetware '25},
	title = {Software {Reuse} in the {Generative} {AI} {Era}: {From} {Cargo} {Cult} {Towards} {Systematic} {Practices}},
	isbn = {979-8-4007-1926-4},
	url = {https://dl.acm.org/doi/10.1145/3755881.3755981},
	doi = {10.1145/3755881.3755981},
	urldate = {2026-09-07},
	booktitle = {Proceedings of the 16th {International} {Conference} on {Internetware}},
	publisher = {Association for Computing Machinery},
	author = {Mikkonen, Tommi and Taivalsaari, Antero},
	month = oct,
	year = {2025},
	pages = {541--544},
}

@article{dewit25YearsWOFOST2019,
	title = {25 years of the {WOFOST} cropping systems model},
	volume = {168},
	issn = {0308-521X},
	url = {https://www.sciencedirect.com/science/article/pii/S0308521X17310107},
	doi = {10.1016/j.agsy.2018.06.018},
	urldate = {2026-09-10},
	journal = {Agricultural Systems},
	author = {de Wit, Allard and Boogaard, Hendrik and Fumagalli, Davide and Janssen, Sander and Knapen, Rob and van Kraalingen, Daniel and Supit, Iwan and van der Wijngaart, Raymond and van Diepen, Kees},
	month = jan,
	year = {2019},
	pages = {154--167},
}

@incollection{liangChapter5Programming2020,
	title = {Chapter 5 - {Programming} methods},
	isbn = {978-0-12-823488-4},
	url = {https://www.sciencedirect.com/science/article/pii/B9780128234884000059},
	doi = {10.1016/B978-0-12-823488-4.00005-9},
	urldate = {2026-09-10},
	booktitle = {Ascend {AI} {Processor} {Architecture} and {Programming}},
	publisher = {Elsevier},
	author = {Liang, Xiaoyao},
	month = jan,
	year = {2020},
	pages = {143--228},
}

@article{stojanovicDesignImplementationDomainspecific2026,
	title = {Design and implementation of a domain-specific language framework using {S}-expressions},
	volume = {87},
	issn = {2590-1184},
	url = {https://www.sciencedirect.com/science/article/pii/S2590118426000146},
	doi = {10.1016/j.cola.2026.101398},
	urldate = {2026-09-10},
	journal = {Journal of Computer Languages},
	author = {Stojanović, Aleksandar and Kovačević, Željko and Kosar, Tomaž},
	month = may,
	year = {2026},
	pages = {101398},
}

@article{huttonBasicModelInterface2020,
	title = {The {Basic} {Model} {Interface} 2.0: {A} standard interface for coupling numerical models in the geosciences},
	volume = {5},
	issn = {2475-9066},
	url = {https://joss.theoj.org/papers/10.21105/joss.02317},
	doi = {10.21105/joss.02317},
	language = {en},
	number = {51},
	urldate = {2026-09-10},
	journal = {Journal of Open Source Software},
	author = {Hutton, Eric W. h and Piper, Mark D. and Tucker, Gregory E.},
	month = jul,
	year = {2020},
	pages = {2317},
}

@article{donatelliModellingCroppingSystems2002,
	series = {Process {Simulation} and {Application} of {Cropping} {System} {Models}},
	title = {Modelling cropping systems—highlights of the symposium and preface to the special issues},
	volume = {18},
	issn = {1161-0301},
	url = {https://www.sciencedirect.com/science/article/pii/S1161030102001041},
	doi = {10.1016/S1161-0301(02)00104-1},
	number = {1},
	urldate = {2026-09-09},
	journal = {European Journal of Agronomy},
	author = {Donatelli, M. and Van Ittersum, M. K. and Bindi, M. and Porter, J. R.},
	month = dec,
	year = {2002},
	pages = {1--11},
}

@article{gao_coupling_2019,
	title = {Coupling components and services for integrated environmental modelling},
	volume = {118},
	issn = {1364-8152},
	url = {https://www.sciencedirect.com/science/article/pii/S1364815218300677},
	doi = {10.1016/j.envsoft.2019.04.003},
	urldate = {2026-09-10},
	journal = {Environmental Modelling \& Software},
	author = {Gao, Fan and Yue, Peng and Zhang, Chenxiao and Wang, Mi},
	month = aug,
	year = {2019},
	pages = {14--22},
}

@article{sweet_transdisciplinary_2025,
	title = {Transdisciplinary coordination is essential for advancing agricultural modeling with machine learning},
	volume = {8},
	issn = {2590-3330, 2590-3322},
	url = {https://www.cell.com/one-earth/abstract/S2590-3322(25)00059-4},
	doi = {10.1016/j.oneear.2025.101233},
	language = {English},
	number = {4},
	urldate = {2026-09-10},
	journal = {One Earth},
	publisher = {Elsevier},
	author = {Sweet, Lily-belle and Athanasiadis, Ioannis N. and Bree, Ron van and Castellano, Andres and Martre, Pierre and Paudel, Dilli and Ruane, Alex C. and Zscheischler, Jakob},
	month = apr,
	year = {2025},
}

@article{aderele_integrating_2025,
	title = {Integrating machine learning with agroecosystem modelling: {Current} state and future challenges},
	volume = {168},
	issn = {1161-0301},
	url = {https://www.sciencedirect.com/science/article/pii/S1161030125001066},
	doi = {10.1016/j.eja.2025.127610},
	urldate = {2026-09-10},
	journal = {European Journal of Agronomy},
	author = {Aderele, Meshach Ojo and Srivastava, Amit Kumar and Butterbach-Bahl, Klaus and Rahimi, Jaber},
	month = jul,
	year = {2025},
	pages = {127610},
}

@article{han_knowledge-guided_2025,
	title = {Knowledge-guided machine learning with multivariate sparse data for crop growth modelling},
	volume = {328},
	issn = {0378-4290},
	url = {https://www.sciencedirect.com/science/article/pii/S0378429025001777},
	doi = {10.1016/j.fcr.2025.109912},
	urldate = {2026-09-10},
	journal = {Field Crops Research},
	author = {Han, Jingye and Shi, Liangsheng and Yang, Qi and Yu, Jin and Athanasiadis, Ioannis N.},
	month = jun,
	year = {2025},
	pages = {109912},
}

@article{xie_coupling_2025,
	title = {Coupling crop growth models and machine learning for scalable winter wheat yield estimation across major wheat regions in {China}},
	volume = {372},
	issn = {0168-1923},
	url = {https://www.sciencedirect.com/science/article/pii/S0168192325003077},
	doi = {10.1016/j.agrformet.2025.110687},
	urldate = {2026-09-10},
	journal = {Agricultural and Forest Meteorology},
	author = {Xie, Jiyuan and Zhang, Dongyan and Jin, Ning and Cheng, Tao and Zhao, Gang and Han, Dong and Niu, Zhen and Li, Weifeng},
	month = sep,
	year = {2025},
	pages = {110687},
}

@article{khruschev_machine_2022,
	title = {Machine learning methods for assessing photosynthetic activity: environmental monitoring applications},
	volume = {14},
	issn = {1867-2450},
	url = {https://pmc.ncbi.nlm.nih.gov/articles/PMC9481805/},
	doi = {10.1007/s12551-022-00982-2},
	number = {4},
	urldate = {2026-09-10},
	journal = {Biophysical Reviews},
	author = {Khruschev, S. S. and Plyusnina, T. Yu. and Antal, T. K. and Pogosyan, S. I. and Riznichenko, G. Yu. and Rubin, A. B.},
	month = aug,
	year = {2022},
	pages = {821--842},
}

@article{ebrahimi_derakhshan_data-driven_2025,
	title = {Data-{Driven} {Modeling} of {Additional} {Root}-{Soil} {Stress} in {Unsaturated} {Clayey} {Silt} at {Varying} {Strain} {Levels}},
	volume = {43},
	url = {https://ui.adsabs.harvard.edu/abs/2025GGEng..43..454E},
	doi = {10.1007/s10706-025-03442-2},
	urldate = {2026-09-10},
	journal = {Geotechnical and Geological Engineering},
	publisher = {Springer},
	author = {Ebrahimi Derakhshan, Masoud and Mamaghanian, Jaber and Razeghi, Hamid Reza},
	month = sep,
	year = {2025},
	note = {ADS Bibcode: 2025GGEng..43..454E},
	pages = {454},
}

@article{urbas_machine_2021,
	title = {Machine learning based nominal root stress calculation model for gears with a progressive curved path of contact},
	volume = {165},
	issn = {0094-114X},
	url = {https://www.sciencedirect.com/science/article/pii/S0094114X21001889},
	doi = {10.1016/j.mechmachtheory.2021.104430},
	urldate = {2026-09-10},
	journal = {Mechanism and Machine Theory},
	author = {Urbas, Uroš and Zorko, Damijan and Vukašinović, Nikola},
	month = nov,
	year = {2021},
	pages = {104430},
}

@article{varghese_machine_2023,
	title = {Machine learning in photosynthesis: {Prospects} on sustainable crop development},
	volume = {335},
	issn = {0168-9452},
	url = {https://www.sciencedirect.com/science/article/pii/S0168945223002121},
	doi = {10.1016/j.plantsci.2023.111795},
	urldate = {2026-09-10},
	journal = {Plant Science},
	author = {Varghese, Ressin and Cherukuri, Aswani Kumar and Doddrell, Nicholas H. and Doss, C. George Priya and Simkin, Andrew J. and Ramamoorthy, Siva},
	month = oct,
	year = {2023},
	pages = {111795},
}

@misc{pythia_dssatpythia_2026,
	title = {{DSSAT}/pythia},
	url = {https://github.com/DSSAT/pythia},
	urldate = {2026-09-10},
	publisher = {DSSAT Foundation},
	author = {Pythia},
	month = aug,
	year = {2026},
}

@misc{pcse_pcse_2025,
	title = {{PCSE}: {The} {Python} {Crop} {Simulation} {Environment} — {Python} {Crop} {Simulation} {Environment} 6.0 documentation},
	url = {https://pcse.readthedocs.io/en/stable/},
	urldate = {2026-09-10},
	author = {PCSE},
	year = {2025},
}

@article{badampudi_large_2024,
	title = {Large scale reuse of microservices using {CI}/{CD} and {InnerSource} practices - a case study},
	volume = {30},
	issn = {1573-7616},
	url = {https://doi.org/10.1007/s10664-024-10595-w},
	doi = {10.1007/s10664-024-10595-w},
	language = {en},
	number = {2},
	urldate = {2026-09-11},
	journal = {Empirical Software Engineering},
	author = {Badampudi, Deepika and Usman, Muhammad and Chen, Xingru},
	month = dec,
	year = {2024},
	pages = {41},
}

@article{jahanshahi_beyond_2025,
	title = {Beyond {Dependencies}: {The} {Role} of {Copy}-{Based} {Reuse} in {Open} {Source} {Software} {Development}},
	volume = {34},
	issn = {1049-331X, 1557-7392},
	url = {https://dl.acm.org/doi/10.1145/3715907},
	doi = {10.1145/3715907},
	language = {en},
	number = {8},
	urldate = {2026-09-11},
	journal = {ACM Transactions on Software Engineering and Methodology},
	author = {Jahanshahi, Mahmoud and Reid, David and Mockus, Audris},
	month = nov,
	year = {2025},
	pages = {1--49},
}

@article{krueger_software_1992,
	title = {Software reuse},
	volume = {24},
	issn = {0360-0300, 1557-7341},
	url = {https://dl.acm.org/doi/10.1145/130844.130856},
	doi = {10.1145/130844.130856},
	language = {en},
	number = {2},
	urldate = {2026-09-14},
	journal = {ACM Computing Surveys},
	author = {Krueger, Charles W.},
	month = jun,
	year = {1992},
	pages = {131--183},
}

@article{garlan_architectural_1995,
	title = {Architectural mismatch: why reuse is so hard},
	volume = {12},
	issn = {07407459},
	url = {http://ieeexplore.ieee.org/document/469757/},
	doi = {10.1109/52.469757},
	number = {6},
	urldate = {2026-09-14},
	journal = {IEEE Software},
	author = {Garlan, D. and Allen, R. and Ockerbloom, J.},
	month = nov,
	year = {1995},
	pages = {17--26},
}

@article{busschaert_net_2022,
	title = {Net irrigation requirement under different climate scenarios using {AquaCrop} over {Europe}},
	volume = {26},
	issn = {1607-7938},
	url = {https://hess.copernicus.org/articles/26/3731/2022/},
	doi = {10.5194/hess-26-3731-2022},
	language = {en},
	number = {14},
	urldate = {2026-09-14},
	journal = {Hydrology and Earth System Sciences},
	author = {Busschaert, Louise and De Roos, Shannon and Thiery, Wim and Raes, Dirk and De Lannoy, Gabriëlle J. M.},
	month = jul,
	year = {2022},
	pages = {3731--3752},
}

@article{grimmer_cross-language_2018,
	title = {Cross-{Language} {Interoperability} in a {Multi}-{Language} {Runtime}},
	volume = {40},
	url = {https://dl.acm.org/doi/abs/10.1145/3201898},
	doi = {10.1145/3201898},
	number = {2},
	urldate = {2026-09-14},
	journal = {ACM Transactions on Programming Languages and Systems},
	publisher = {Association for Computing Machinery},
	author = {Grimmer, Matthias and {View Profile} and Schatz, Roland and {View Profile} and Seaton, Chris and {View Profile} and Würthinger, Thomas and {View Profile} and Luján, Mikel and {View Profile} and Mössenböck, Hanspeter and {View Profile}},
	month = may,
	year = {2018},
	pages = {1--43},
}

@article{chisnall_challenge_2013,
	title = {The challenge of cross-language interoperability},
	volume = {56},
	url = {https://dl.acm.org/doi/10.1145/2534706.2534719},
	doi = {10.1145/2534706.2534719},
	number = {12},
	urldate = {2026-09-14},
	journal = {Communications of the ACM},
	publisher = {Association for Computing Machinery},
	author = {Chisnall, David and {View Profile}},
	month = dec,
	year = {2013},
	pages = {50--56},
}

@misc{isoiec_isoiec_2004,
	title = {{ISO}/{IEC} 1539-1:2004 {Programming} languages — {Fortran}},
	url = {https://www.iso.org/standard/39691.html},
	language = {en},
	urldate = {2026-09-21},
	author = {ISO/IEC},
	year = {2004},
}

@misc{isoiec_isoiec_2023,
	title = {{ISO}/{IEC} 1539-1:2023 {Programming} languages — {Fortran}},
	url = {https://www.iso.org/standard/82170.html},
	language = {en},
	urldate = {2026-09-21},
	author = {ISO/IEC},
	year = {2023},
}

@incollection{huang_more_2026,
	address = {New York, NY, USA},
	title = {More {Code}, {Less} {Reuse}: {Investigation} on {Code} {Quality} and {Reviewer} {Sentiment} towards {AI}-generated {Pull} {Requests}},
	isbn = {979-8-4007-2474-9},
	url = {https://dl.acm.org/doi/10.1145/3793302.3793622},
	urldate = {2026-10-07},
	booktitle = {Proceedings of the 23rd {International} {Conference} on {Mining} {Software} {Repositories}},
	publisher = {Association for Computing Machinery},
	author = {Huang, Haoming and Jaisri, Pongchai and Shimizu, Shota and Chen, Lingfeng and Nakashima, Sota and Rodríguez-Pérez, Gema},
	month = jul,
	year = {2026},
	pages = {1024--1028},
}

\end{document}